\RequirePackage[mathlines]{lineno}
\documentclass[amsmath,amssymb,twocolumn,prd,floatfix,showpacs, nofootinbib]{revtex4-1}
\usepackage{tabularx}  
\usepackage{bm, color} 
\usepackage{overpic,subfigure} 
\usepackage{multirow}
\usepackage{array}
\usepackage{dcolumn} 
\usepackage[symbol]{footmisc}
\usepackage{epstopdf}
\RequirePackage{xspace}
\newcommand{\gev}{\ensuremath{\mathrm{\,Ge\kern -0.1em V}}\xspace}
\newcommand{\mev}{\ensuremath{\mathrm{\,Me\kern -0.1em V}}\xspace}
\newcommand{\mevcc}{\ensuremath{{\mathrm{\,Me\kern -0.1em V\!/}c^2}}\xspace}

\def\fz#1       {\ensuremath{f_0({#1})}\xspace}

\usepackage{lineno}
\usepackage{hyperref}
\newcommand{\BESIIIorcid}[1]{\href{https://orcid.org/#1}{\hspace*{0.1em}\raisebox{-0.45ex}{\includegraphics[width=1em]{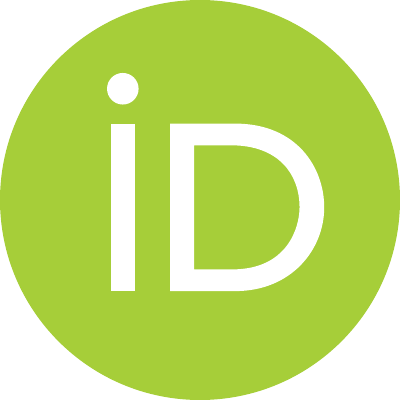}}}}
\hypersetup{hypertex=true,
	        colorlinks = true,
            linkcolor = blue,
            urlcolor = blue,
            citecolor = blue}

\begin{document}

\title{\boldmath Observation of $\eta_c\to p \bar n\pi^-+c.c.$ via $\psi(3686)\to \pi^0h_c,h_c\to \gamma \eta_c$}
\author{
  M.~Ablikim$^{1}$\BESIIIorcid{0000-0002-3935-619X},
M.~N.~Achasov$^{4,c}$\BESIIIorcid{0000-0002-9400-8622},
P.~Adlarson$^{84}$\BESIIIorcid{0000-0001-6280-3851},
X.~C.~Ai$^{90}$\BESIIIorcid{0000-0003-3856-2415},
C.~S.~Akondi$^{32A,32B}$\BESIIIorcid{0000-0001-6303-5217},
R.~Aliberti$^{40}$\BESIIIorcid{0000-0003-3500-4012},
A.~Amoroso$^{83A,83C}$\BESIIIorcid{0000-0002-3095-8610},
Q.~An$^{79,66,\dagger}$,
Y.~H.~An$^{90}$\BESIIIorcid{0009-0008-3419-0849},
M.~S.~Anderson$^{40}$\BESIIIorcid{0009-0008-1550-2632}
% ...
\\
\vspace{0.2cm}
(BESIII Collaboration)\\
\vspace{0.2cm} {\it
$^{1}$ Institute of High Energy Physics, Beijing 100049, People's Republic of China\\
% ...
$^{4}$ Budker Institute of Nuclear Physics SB RAS (BINP), Novosibirsk 630090, Russia\\
% ...
$^{32}$ INFN Sezione di Ferrara, (A)INFN Sezione di Ferrara, I-44122, Ferrara, Italy; (B)University of Ferrara, I-44122, Ferrara, Italy\\
% ...
$^{40}$ Johannes Gutenberg University of Mainz, Johann-Joachim-Becher-Weg 45, D-55099 Mainz, Germany\\
% ...
$^{66}$ State Key Laboratory of Particle Detection and Electronics, Beijing 100049, Hefei 230026, People's Republic of China\\
% ...
$^{79}$ University of Science and Technology of China, Hefei 230026, People's Republic of China\\
% ...
$^{83}$ University of Turin and INFN, (A)University of Turin, I-10125, Turin, Italy; (B)University of Eastern Piedmont, I-15121, Alessandria, Italy; (C)INFN, I-10125, Turin, Italy\\
$^{84}$ Uppsala University, Box 516, SE-75120 Uppsala, Sweden\\
% ...
$^{90}$ Zhengzhou University, Zhengzhou 450001, People's Republic of China\\

\vspace{0.2cm}
$^{\dagger}$ Deceased\\
% ...
$^{c}$ Also at the Novosibirsk State University, Novosibirsk, 630090, Russia\\
% ...
}

}

\begin{abstract}
  Utilizing $(2.712\pm0.014)\times10^9$ $\psi(3686)$ events collected by the
  BESIII detector operating at the BEPCII collider, we report the first
  observation of the hadronic decay $\eta_c\to p \bar n\pi^-+c.c.$ via
  $\psi(3686)\to \pi^0h_c$, $h_c\to \gamma \eta_c$, with a significance greater
  than $10\sigma$. The product branching fraction of $\psi(3686)\to \pi^0h_c$,
  $h_c\to \gamma \eta_c$, and $\eta_c\to p \bar n\pi^-+c.c.$ is determined to
  be $(3.87\pm0.21\pm0.26) \times10^{-6}$.
Combining this result with the world-average branching fractions of
$\psi(3686)\to \pi^0h_c$ and $h_c\to \gamma \eta_c$, we determine the branching
fraction of $\eta_c\to p \bar n\pi^-+c.c.$ to be
$(8.17\pm0.44\pm1.01)\times10^{-3}$,  
where the first and second uncertainties are statistical and systematic, respectively.

\end{abstract}

\maketitle

\nolinenumbers
\section{Introduction}

The $\eta_c$ meson, the $1S$ charmonium state with $J^{PC}=0^{-+}$,
cannot be produced directly in $e^+e^-$ annihilation, since the virtual photon
carries $J^{PC}=1^{--}$ and the coupling is forbidden by both total angular
momentum and parity conservation.
As a result, the decays of the $\eta_c$ have not been studied as extensively as those of the vector charmonium states $J/\psi$ and $\psi(3686)$, either experimentally or theoretically.
However, the $\eta_c$ meson can be produced via two direct
processes, the radiative transitions $\psi(3686)\to\gamma\eta_c$ and $J/\psi\to\gamma\eta_c$, or via the
sequential decay $\psi(3686)\to\pi^0 h_c$ with $h_c\to\gamma\eta_c$.
Compared with these direct processes, the sequential decay offers a cleaner
environment for studying $\eta_c$ decays, since the signal yield can be extracted from
the $h_c$ mass spectrum without the interference between
$\psi(3686)\to\gamma\eta_c\to\gamma+\text{hadrons}$ and the direct radiative
decay $\psi(3686)\to\gamma+\text{hadrons}$ that affects the $\eta_c$ mass spectrum.
While baryonic final states have been extensively studied in the decays of $J/\psi$, $\psi(3686)$, and $\chi_{c0,1,2}$~\cite{ref::pppipi,ref::pppi0pi0,ref::ppkk}, little is known about the baryonic decays of $\eta_c$: only a limited number of modes have been measured,
$p\bar p$~\cite{ref::etacpp}, $\Lambda\bar
\Lambda$~\cite{ref::etaclamlam}, $\bar {\Lambda(1520)}
\Lambda$~\cite{ref::etaclamlam2}, $\Sigma^+\bar
\Sigma^-$~\cite{ref::etac2sigma}, $\Xi^+\bar \Xi^-$~\cite{ref::etac2sigma},
$p\bar p \pi^0$~\cite{ref::etacpppi0}, $p\bar p \pi^+
\pi^-$~\cite{ref::etacpppipi} and $pK^-\bar \Lambda$~\cite{ref::etacpklam}.  In
this regard, the sum of the branching fractions of all currently known $\eta_c$ decay
modes is only about 60\%. Searching for these decay modes is essential for a
better understanding of baryonic decay mechanisms.

Among these, the branching fraction of $\eta_c \to p\bar p \pi^0$ was previously measured to
be $(3.4\pm1.3)\times 10^{-3}$ by the BESIII Collaboration~\cite{ref::etacpppi0}.
Measuring the isospin-related decay $\eta_c\to p \bar{n} \pi^-$ provides an important test of isospin symmetry in $\eta_c$ baryonic decays and allows a comparison with the previously measured $\eta_c \to p\bar p \pi^0$ channel.
Moreover, an enhancement
near the $p\bar{p}$ threshold has been observed in studies of $J/\psi \to
\gamma p\bar{p}$~\cite{ref::ppbar1,ref::ppbar2}.
This observation has motivated numerous studies of baryon-antibaryon final states in charmonium decays, e.g., $\eta_c\to B\bar B' P$, where
$B$ and $\bar B'$ denote possible baryons, and $P$ denotes a pseudoscalar meson.
Measurements of these modes may offer deeper insight into the origin of the threshold enhancement in the $B\bar B'$ system~\cite{Haidenbauer:2006au}.

In this paper, we present the first observation of the hadronic decay of
$\eta_c\to p \bar n\pi^-$ via $\psi(3686)\to \pi^0h_c$, $h_c\to \gamma \eta_c$,
based on a data sample of $(2.712\pm0.014)\times10^9$
$\psi(3686)$ events~\cite{ref::psip-num-inc} collected with the BESIII
detector.  Throughout this paper, charge-conjugate modes are implied.

\section{BESIII DETECTOR AND MONTE CARLO SIMULATION}
\label{sec:BES}

The BESIII detector~\cite{Ablikim:2009aa} records symmetric $e^+e^-$ collisions
provided by the BEPCII storage ring~\cite{yu2026sixteen} in the
center-of-mass energy range from 1.84 to 4.95~GeV. A peak luminosity of $1.1 \times 10^{33}\;\text{cm}^{-2}\text{s}^{-1}$
has been achieved at $\sqrt{s} =
3.773\;\text{GeV}$
~\cite{Ablikim:2019hff,EcmsMea,EventFilter}.
The cylindrical
core of the BESIII detector covers 93\% of the full solid angle and consists of
a helium-based multilayer drift chamber~(MDC), a time-of-flight system~(TOF),
and a CsI(Tl) electromagnetic calorimeter~(EMC), all enclosed in a
superconducting solenoidal magnet providing a 1.0~T magnetic field.  The
solenoid is surrounded by an octagonal flux-return yoke made of steel,
interleaved with resistive-plate-counter muon-identification modules.  The
charged-particle momentum resolution at $1~{\rm GeV}/c$ is $0.5\%$, and the
${\rm d}E/{\rm d}x$ resolution is $6\%$ for electrons from Bhabha scattering.
The EMC measures photon energies with a resolution of $2.5\%$ ($5\%$) at
$1$~GeV in the barrel (end cap) region. The time resolution of the plastic scintillator TOF is 68~ps in the barrel region and 110~ps
in the end cap region.  The end cap TOF system was upgraded in 2015 with multigap resistive
plate chamber technology, providing a time resolution of 60~ps; this upgrade
benefits 83\% of the data used in this analysis~\cite{etof}.

Monte Carlo (MC) simulated data samples, produced with a {\sc
geant4}-based~\cite{geant4} software package that includes the geometric
description of the BESIII detector and the detector response, are used to
determine detection efficiencies and to estimate backgrounds. The simulation
models the beam energy spread and initial state radiation (ISR) in the $e^+e^-$
annihilations with the generator {\sc kkmc}~\cite{ref:kkmc}.  The inclusive MC
sample includes the production of the $\psi(3686)$ resonance, the ISR
production of the $J/\psi$, and the continuum processes incorporated in {\sc
kkmc}.  All particle decays are modelled with {\sc
evtgen}~\cite{ref:evtgen}, using branching fractions either taken from the
Particle Data Group (PDG)~\cite{ref::pdg2026}, when available, or otherwise
estimated with {\sc lundcharm}~\cite{ref:lundcharm}.  Final state radiation
from charged final-state particles is incorporated using the {\sc photos}
package~\cite{photos2}.

Exclusive MC samples are generated for the efficiency calculation as follows: to account for the effect of
intermediate resonance structures on the efficiency, the process $\psi(3686)\to
\pi^0h_c$ is simulated with the \textsc{partwave} model~\cite{Ryd:2005zz}, the
process $h_c\to \gamma \eta_c$ with the AngSam model~\cite{ref:evtgen},
and the $\eta_c\to p \bar n \pi^-$ decay with a signal MC
model developed from a partial-wave analysis performed with
TFPWA~\cite{Jiang:2024vbw}, including the dominant sub-processes $N(1440)$,
$N(1520)$, $N(1535)$, $N(1650)$, $N(1720)$, and $N(1900)$, with masses and
widths quoted from the PDG~\cite{ref::pdg2026}.
For background studies, the signal events in the inclusive MC sample are removed and replaced with events from the exclusive MC.

\section{EVENT SELECTION}
\label{sec:selection}

Candidate events are reconstructed in the hadronic decay $\psi(3686)\to
\pi^0h_c$, followed by the radiative decay $h_c\to \gamma \eta_c$ and, in turn,
by the hadronic decay $\eta_c\to p \bar n\pi^-$.  Signal events
are required to contain at least three photon candidates and two charged-track
candidates.

Photon candidates are reconstructed from showers in the EMC. The deposited
energy of each shower must exceed 25~MeV in the barrel region ($|\cos \theta|<
0.80$, where $\theta$ denotes the polar angle with respect to the $z$-axis, the
symmetry axis of the MDC) or 50~MeV in the end cap region ($0.86
<|\cos \theta|< 0.92$). To exclude showers originating from charged tracks, the
opening angle between the EMC shower and the position of the closest charged track at
the EMC must be greater than 10 degrees as measured from the interaction point
(IP). To suppress electronic noise and unrelated showers, the difference
between the EMC time and the event start time is required to be within (0,
700)\,ns.

Charged tracks detected in the MDC are required to satisfy $|\rm{cos\theta}|<0.93$ and to have a distance of closest approach to the IP of $|V_{z}|<10$ cm (along the $z$-axis) and $|V_{xy}|<1$ cm (in the transverse plane).

Particle identification~(PID) for charged tracks combines measurements of the
specific ionization energy loss 
d$E$/d$x$ in the MDC and the flight time in the TOF to form likelihoods
$\mathcal{L}(h)$ for each hadron hypothesis $h~(h=p, K, \pi)$.  The charged
tracks with $\mathcal{L}(p)>\mathcal{L}(\pi)$ and
$\mathcal{L}(p)>\mathcal{L}(K)$ are assigned as protons, and all remaining tracks satisfying 
$\mathcal{L}(\pi)>\mathcal{L}(K)$ are identified as pions.

\begin{figure*}[!htbp]
  \centering
  \includegraphics[width=1.0\linewidth]{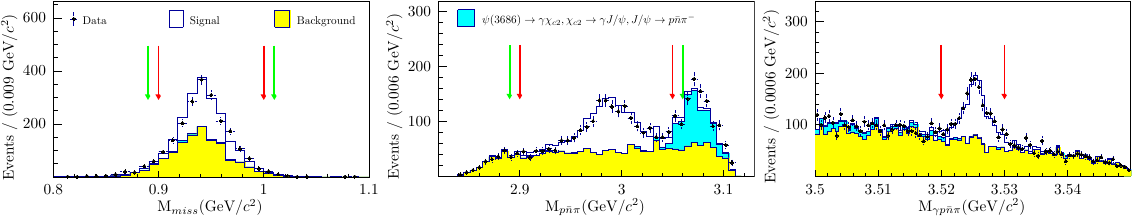}\\
  \caption{Comparisons of the $M_{\rm miss}$, $M_{p \bar n \pi^{-}}$ and
    $M_{\gamma p \bar n \pi^{-}}$ distributions of the final-state particles of
    the accepted candidates for $\eta_c\to p \bar n\pi^{-}$ between data and
    MC.  The black dots with error bars are data, the empty histograms are the
    signal MC sample, and the yellow histograms are the simulated backgrounds
    from the inclusive MC sample.
    The signal regions are indicated by the red arrows, while the sideband
    regions are indicated by the green arrows.
  }
  \label{fig:etac_pnpi}
\end{figure*}

The missing $\bar n$ is inferred from the detected $\pi^0$, $\gamma$, $p$, and
$\pi^-$ particles. Let $P_{\text{CMS}} = (E_{\text{cm}}, \mathbf{0})$ be the
total four-momentum in the center-of-mass system; the missing four-momentum is
defined as
\begin{linenomath}
  \begin{equation}
    P_{\text{miss}} = P_{\text{CMS}} - p_p - p_{\pi^-} - p_{\gamma}
    - p_{\pi^0} = (E_{\text{miss}}, \mathbf{p}_{\text{miss}}),
  \end{equation}
\end{linenomath}
and the missing
mass $M_{\text{miss}} = \sqrt{E_{\text{miss}}^2 -
|\mathbf{p}_{\text{miss}}|^2}$ is interpreted as the invariant mass of the
$\bar n$. 
The signal region is defined as $(0.9, 1.0)~\text{GeV}/c^2$, while the sideband
regions are defined as $M_{\text{miss}} < 0.89~\text{GeV}/c^2$ and
$M_{\text{miss}} > 1.01~\text{GeV}/c^2$, as shown in Fig.~\ref{fig:etac_pnpi}(left).

To reject backgrounds associated with $\Lambda$ decays, the $p\pi^-$ invariant
mass is required to be greater than 1.15~GeV/$c^2$. To suppress backgrounds
from $\psi(3686)\to \gamma\chi_{c2}$, $\chi_{c2}\to \gamma J/\psi$,
$J/\psi\to p\bar n\pi^-$, 
The signal region is defined as $2.90 < M_{p\bar n\pi^-} <
3.05~\text{GeV}/c^2$, while the sideband regions are defined as $M_{p\bar
n\pi^-} < 2.86~\text{GeV}/c^2$ and $M_{p\bar n\pi^-} > 3.09~\text{GeV}/c^2$,
as shown in Fig.~\ref{fig:etac_pnpi}(middle).
A kinematic fit constraining the neutron mass
is applied to the selected
events under the hypothesis $e^+ e^- \to \pi^0 \gamma p \bar n \pi^-$.
If more than one combination survives in an event, the one with the smallest
$\chi_{\rm 1C}^{2}$ from the kinematic fit is retained.  The requirement on
$\chi_{\rm 1C}^2$ is optimized with the figure of merit (FOM) defined as $
\mathrm{FOM} =
\mathit{S}/\sqrt{\mathit{S}+\mathit{B}}.$
Here $S$ is the number of events from the signal MC sample, normalized according to the pre-measured branching fractions before applying the $\chi_{\rm 1C}^2$ requirement; $B$ is the number of background events from the inclusive MC sample, normalized to the data size.
Based on this optimization, $\chi_{\rm 1C}^2<5$ is chosen as the nominal
requirement.

The potential background components from $\psi(3686)$ decays are studied by
analyzing the inclusive MC sample with the generic event-type analysis tool
TopoAna~\cite{topo}.
No significant peaking background is observed near either the $h_c$ or the $\eta_c$ mass peak.
Furthermore, the possible continuum background
contribution is evaluated with the data sample taken at $\sqrt s =$
3.650 GeV, corresponding to an integrated luminosity of 0.4
fb$^{-1}$~\cite{lum}.  As no events survive the selection criteria,
this contribution is neglected.

\section{SIGNAL YIELD AND BRANCHING FRACTION}

To determine the signal yield, an unbinned maximum-likelihood fit is performed
on the distribution of the recoil mass against the $\pi^0$, denoted as
$M_{\pi^0}^{\rm recoil}$, for the accepted candidates in both the $\eta_c$ and
$\bar n$ signal regions.

\begin{figure*}[htbp]
  \centering
  \includegraphics[width=0.9\linewidth]{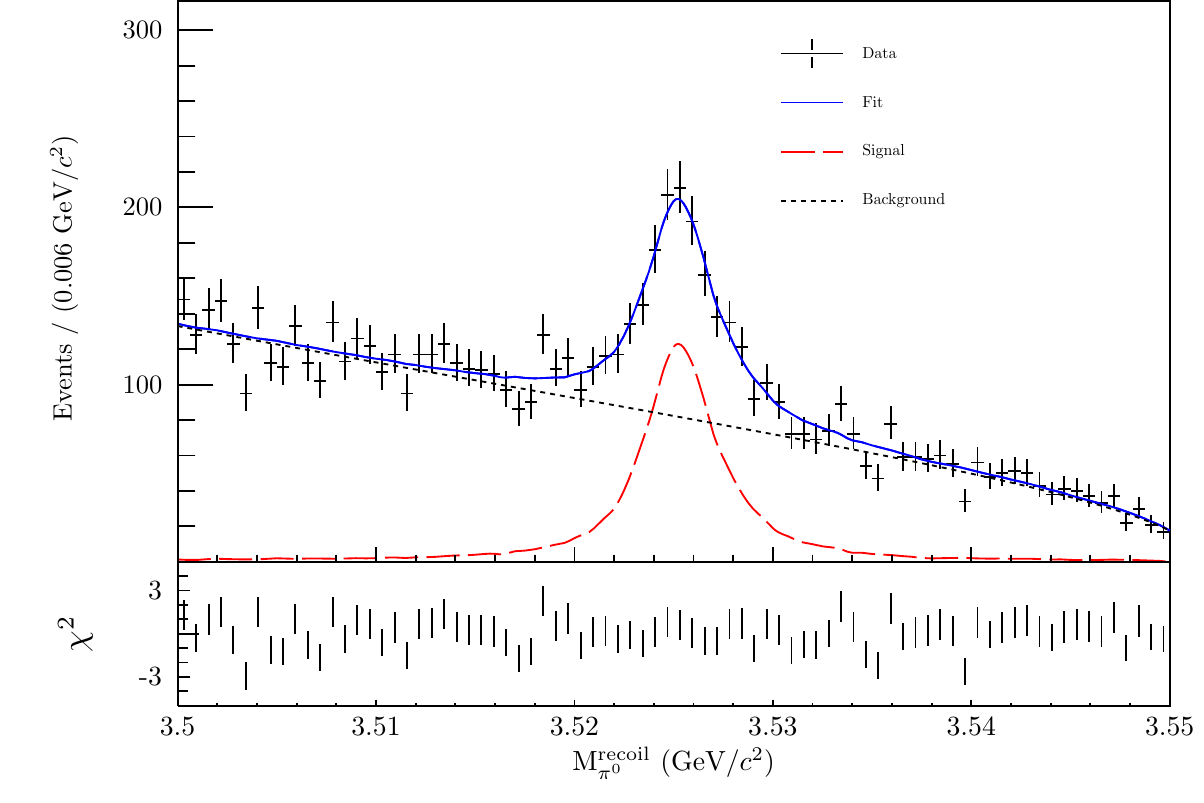}
  \caption{
    Fit to the $M_{\pi^0}^{\rm recoil}$ distribution of the accepted candidates
    in data(shown as dots with error bars) in the $\eta_c$ and $\bar n $ signal
    regions.
    The blue solid curve is the fit result, the red curve is the
    signal component, and the black curve is the fitted background component.}
  \label{fitfig}
\end{figure*}

In the fit, the $h_c$ signal shape is described by the MC-simulated signal shape, and the background is described by an ARGUS function~\cite{ref::argus}.
Figure~\ref{fitfig} shows the fit result; the signal yield is determined to be
\begin{linenomath}
  \begin{equation}
    N_{\eta_c}^{\rm obs}=1244.8\pm67.7_{\rm stat}.
  \end{equation}
\end{linenomath}
The statistical significance of the signal
is found to be greater than $10\sigma$, as
determined by the change in log-likelihood, $\Delta(\rm{ln}\mathcal{L}) = \rm{ln}\mathcal{L}_{\rm max} -
\rm{ln}\mathcal{L}_{0}$, for $\Delta ndf = 1$.~Here, $\mathcal{L}_{\rm max}$ and
$\mathcal{L}_{0}$ are the maximum likelihoods with and without the signal
component in the fit, and $\Delta ndf$ is the change in the number of degrees
of freedom.  Events in the $\eta_c$ and $\bar n$ sideband regions are also
examined; no peaking background is found in the $M_{\pi^0}^{\rm
recoil}$ distributions, and such backgrounds are therefore neglected in this work.

\begin{figure*}[!htbp]
  \centering
  \includegraphics[width=1.0\linewidth]{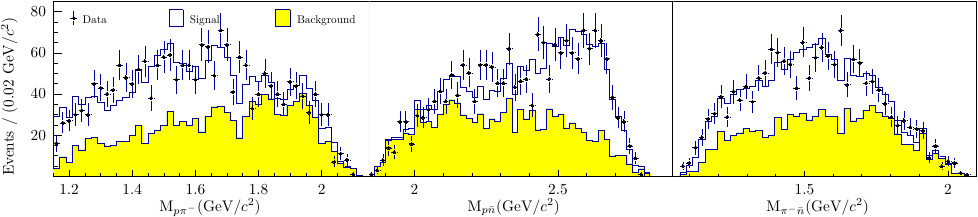}\\
  \includegraphics[width=1.0\linewidth]{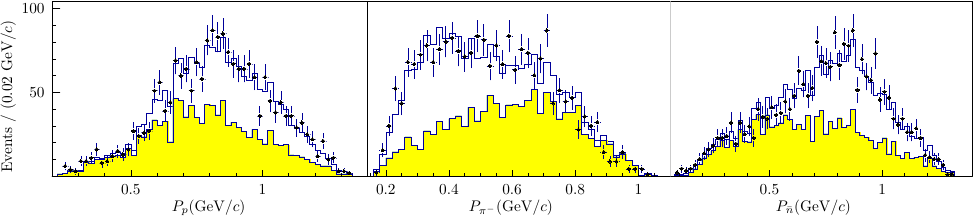}\\
  \includegraphics[width=1.0\linewidth]{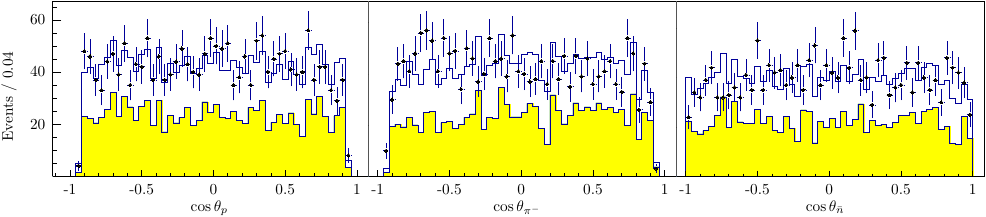}\\
  \caption{Comparisons of the two-body invariant mass, momentum and
    $\cos\theta$ distributions of the final-state particles of the accepted
    candidates for $\eta_c\to p \bar n\pi^{-}$ between data and MC simulation.  The black
    dots with error bars are data, the
    empty histograms are the signal MC sample, and the yellow histograms are
    the simulated backgrounds from the inclusive MC sample. Events are further
    required to satisfy $|M^{\rm recoil}_{\pi^{0}}-3.525|<0.008$
  GeV/$c^2$.}
  \label{fig:etac_pnpi1}
\end{figure*}

Figure~\ref{fig:etac_pnpi1} shows the distributions of the momenta and
polar-angle cosines of the final-state particles, as well as their two-body
invariant masses, for the accepted $\eta_c \to p \bar n \pi^-$ candidates in
data and the signal MC sample.
No significant enhancement at the $p\bar n$ threshold is observed in the
$M_{p\bar n}$ spectrum.
The good agreement between data and MC simulation supports the
reliability of the detection efficiency, which is determined from the signal MC
sample to be
\begin{linenomath}
  \begin{equation}
    \epsilon=(11.85\pm0.05_{\rm MCstat})\%,
  \end{equation}
\end{linenomath}
where the uncertainty is due to the finite MC statistics.

The product of the branching fractions of $\psi(3686)\to \pi^0h_c$, $h_c\to
\gamma \eta_c$ and $\eta_c\to p\bar n\pi^-$ is calculated as
\begin{linenomath}
  \begin{equation}
    \begin{aligned}
    &\mathcal{B}(\psi(3686)\to \pi^0h_c)\cdot\mathcal{B}(h_c\to \gamma \eta_c)\cdot \mathcal{B}(\eta_c\to p\bar n\pi^-) \\
    &=\frac{N^{\rm obs}_{\eta_c}}{N_{\psi(3686)}\cdot\epsilon},
    \end{aligned}
    \label{eq:BR}
  \end{equation}
\end{linenomath}
where $\mathcal{B}(\psi(3686)\to \pi^0h_c)$,  $\mathcal{B}(h_c\to \gamma
\eta_c)$, and  $\mathcal{B}(\eta_c\to p\bar n\pi^-)$ are the branching
fractions of the corresponding decays,
$N_{\psi(3686)}$ is the total number of $\psi(3686)$ events in data,
$N^{\rm obs}_{\eta_c}$ is the number of observed signal
events from the fit, and $\epsilon$ is the detection efficiency.
Combining the result with the branching fractions of $\psi(3686)\to \pi^0h_c$ and $h_c\to
\gamma \eta_c$ taken from the PDG~\cite{ref::pdg2026}, the branching fraction
of $\eta_c\to p\bar n\pi^-$ is determined.

Substituting the measured quantities into Eq.~(\ref{eq:BR}), we obtain
\begin{linenomath}
  \begin{equation}
    \begin{aligned}
    & \mathcal{B}(\psi(3686)\to \pi^0h_c)\cdot\mathcal{B}(h_c\to \gamma \eta_c)\cdot
    \mathcal{B}(\eta_c\to p\bar n\pi^-) \\
    & =(3.87\pm 0.21_{\rm stat})\times 10^{-6}.
    \end{aligned}
  \end{equation}
\end{linenomath}
The systematic uncertainties in the branching fraction measurement are discussed in the next section.

\section{SYSTEMATIC UNCERTAINTY}
\label{sec:systematics}

The systematic uncertainties in the branching fraction measurement arise from
various sources, as summarized in Table~\ref{tab:systematic}.

The total number of $\psi(3686)$ events is measured to be
$N_{\psi(3686)}=(2.712\pm0.014)\times10^9$ using the inclusive hadronic data
sample, as described in Ref.~\cite{ref::psip-num-inc}; the corresponding
uncertainty is 0.5\%.

The systematic uncertainties associated with tracking and PID for the $\pi^-$
and $p$ are estimated with the control sample $J/\psi \to p\bar p
\pi^+\pi^-$~\cite{ref::tracking}.
A systematic uncertainty of 1.0\% per charged track is assigned to both
tracking and PID, amounting to 2.0\% each for the two charged tracks in the
final state.

The systematic uncertainty for photon detection is assigned as 1.0\% per
photon, based on a study of $J/\psi\to\pi^+\pi^-\pi^0$~\cite{ref::gamma-recon}.
Since the final state contains three independent photons (one from $h_c$ and
two from $\pi^0$), the total uncertainty from photon selection is 3.0\%.

The systematic uncertainty associated with the fit to the $M_{\pi^0}^{\rm recoil}$ distribution
comprises four sources.
The uncertainty due to the background shape is estimated by replacing the ARGUS
function with a first-order Chebyshev function.
The uncertainty due to possible peaking backgrounds is estimated by checking whether
the simulated background shape can mimic the signal in the fit.
The uncertainty due to the signal shape is estimated by comparison with a fit
in which a Gaussian function $G(m) =
e^{-(m-\mu)^2/(2\sigma^2)}/(\sqrt{2\pi}\sigma)$ with free $\mu$ and $\sigma$ is added.
The systematic uncertainty from the fitting range is determined by
varying the fitting range by 3.5~MeV/$c^2$, corresponding to the mass
resolution of the $h_{c}$ obtained from the fit to the signal MC sample.  Adding these
four contributions in quadrature gives a total fit-related systematic
uncertainty of 2.0\%.

The systematic uncertainty from the 1C kinematic fit is estimated by comparing
the signal efficiencies before and after applying a helix parameter correction;
the correction factors are obtained from Ref.~\cite{ref::helixp}.  The change
in the signal efficiency, 1.5\%, is assigned as the systematic uncertainty.

The systematic uncertainty due to the limited statistics of the signal MC
sample is 0.4\%.

The systematic uncertainty from the MC model is determined by varying the
resonance masses and widths in the TFPWA signal MC sample within their
respective uncertainties~\cite{ref::pdg2026}.
The resulting change in signal efficiency, 3.4\%, is taken as the systematic
uncertainty.

The systematic uncertainty from the $\eta_c$ mass window is evaluated by
varying its boundaries by $\pm 10$~MeV/$c^2$ around the nominal range of (2.90,
3.05)~GeV/$c^2$. The larger of the two resulting variations in the branching
fraction, 3.3\%, is taken as the systematic uncertainty.

The systematic uncertainty from the $\Lambda$ veto is evaluated by varying
the veto range by $\pm 10$~MeV/$c^2$.
The larger of the two resulting changes in the branching fraction,
1.3\%, is assigned as the corresponding systematic uncertainty.

The total systematic uncertainty is obtained by adding all individual
contributions in quadrature.

When deriving the branching fraction of $\eta_c\to p \bar n \pi^-$, the
world-average values of the branching fractions of $\psi(3686)\to \pi^0h_c$ and
$h_c\to \gamma \eta_c$ are used.
Their uncertainties from the PDG~\cite{ref::pdg2026} are 6.8\% and 7.8\%, respectively.

\begin{table*}[htb]
  \centering
  \caption{Relative systematic uncertainties in the measurement of
  the branching fraction of $\eta_c\to p \bar n \pi^-+c.c.$.}
  \begin{tabular}{lc}
    \hline\hline
    Source & Uncertainty (\%) \\ \hline
    $N_{\psi(3686)}$                           & 0.5  \\
    Tracking                                   & 2.0  \\
    PID                                        & 2.0  \\
    $\gamma$ selection                         & 3.0  \\
    Fit to $M_{\pi^0}^{\rm recoil}$           & 2.0  \\
    1C kinematic fit                           & 1.5  \\
    MC statistics                              & 0.4  \\
    MC model                               & 3.4  \\
    $\eta_{c}$ mass window requirement          & 3.3  \\
    $\Lambda$ veto                              & 1.3  \\
    $\mathcal B_{\psi(3686)\to \pi^0 h_c}$     & 6.8  \\
    $\mathcal B_{h_c \to \gamma \eta_c}$       & 7.8  \\
    Tot                                        & 12.4  \\ 
    \hline\hline
  \end{tabular}
  \label{tab:systematic}
\end{table*}

\section{SUMMARY}

By analyzing a data sample of $(2.712\pm0.014)\times10^9$
$\psi(3686)$ events collected with the BESIII detector, we report the first
observation of $\eta_c\to p \bar n\pi^-$ via $\psi(3686)\to
\pi^0h_c,h_c\to \gamma \eta_c$, with a statistical significance exceeding $10\sigma$. We
measure the product branching fraction of $\psi(3686)\to \pi^0h_c$, $h_c\to
\gamma \eta_c$, and $\eta_c\to p \bar n\pi^-$ to be $(3.87\pm0.21_{\rm
stat}\pm0.26_{\rm syst})\times10^{-6}$.  Combining this result with the world
averages of $\mathcal{B}(\psi(3686)\to \pi^0h_c) = (7.4 \pm 0.5) \times 10^{-4}$ and
$\mathcal{B}(h_c\to \gamma\eta_c) = (64 \pm 5)\%$ 
from the PDG~\cite{ref::pdg2026}, we obtain
$\mathcal{B}(\eta_c\to p \bar n\pi^-) = (8.17 \pm 0.44_{\rm stat} \pm 1.01_{\rm syst}) \times 10^{-3}.$
Compared with the branching fraction of its isospin-symmetric partner decay,
$\mathcal{B}(\eta_c\to p \bar p \pi^0) = (3.5 \pm 1.3) \times
10^{-3}$~\cite{ref::etacpppi0}, the ratio of the two branching fractions
is $ 2.6 \pm 1.0$.
The current precision is insufficient to distinguish between different isospin amplitudes;
however, no significant deviation of
the central value from the naive expectation of 2 is observed within the
uncertainties, indicating similar dynamics for the isospin-symmetric and
charged decay modes.  In addition, the $p \bar n$ mass spectrum has been
examined, and no significant enhancement near the $p \bar n$ mass threshold is
observed.

\section{Acknowledgement}

The BESIII Collaboration thanks the staff of BEPCII (https://cstr.cn/31109.02.BEPC) and the IHEP computing center for their strong support. This work is supported in part by National Key R\&D Program of China under Contracts Nos. 2025YFA1613900, 2023YFA1606000, 2023YFA1606704; National Natural Science Foundation of China (NSFC) under Contracts Nos. 11635010, 11935015, 11935016, 11935018, 12025502, 12035009, 12035013, 12061131003, 12192260, 12192261, 12192262, 12192263, 12192264, 12192265, 12221005, 12225509, 12235017, 12342502, 12361141819, 12535005; the Chinese Academy of Sciences (CAS) Large-Scale Scientific Facility Program; the Strategic Priority Research Program of Chinese Academy of Sciences under Contract No. XDA0480600; CAS under Contract No. YSBR-101; 100 Talents Program of CAS; The Institute of Nuclear and Particle Physics (INPAC) and Shanghai Key Laboratory for Particle Physics and Cosmology; Agencia Nacional de Investigaci\'on y Desarrollo de Chile (ANID), Chile under Contract No. ANID CCTVal CIA250027; Istituto Nazionale di Fisica Nucleare, Italy; Knut and Alice Wallenberg Foundation under Contracts Nos. 2021.0174, 2021.0299, 2023.0315; Ministry of Development of Turkey under Contract No. DPT2006K-120470; National Research Foundation of Korea under Contract No. RS-2026-25486791; National Science and Technology fund of Mongolia; Polish National Science Centre under Contract No. 2024/53/B/ST2/00975; STFC (United Kingdom); Swedish Research Council under Contract No. 2019.04595; U. S. Department of Energy under Contract No. DE-FG02-05ER41374


\end{document}